\documentclass[twocolumn,prb,floatfix]{revtex4-2}

\usepackage{graphicx}
\usepackage{amsmath}
\usepackage{amssymb}
\usepackage{bm}
\usepackage{multirow}
\usepackage{dcolumn}
\usepackage{hyperref}
\usepackage{tikz}
\usepackage{comment}
\usepackage[normalem]{ulem}
\hypersetup{colorlinks=true, linkcolor=blue, citecolor=blue}

\newcommand{\ang}[1]{\left\langle #1 \right\rangle}

\newcommand{\ve}{\varepsilon}

\newcommand{\mbf}[1]{\mathbf{#1}}

\newcommand{\mcl}[1]{\mathcal{#1}}

\begin{document}

\title{Ultrafast Optical Control of Competing Orders in an Unconventional Superconductor}

\author{Apollo Albright}
\affiliation{Theoretical Division, Los Alamos National Laboratory, Los Alamos, New Mexico 87545, USA}
\affiliation{Department of Physics, Boston University, Boston, Massachusetts 02215, USA}

\author{Benedikt Fauseweh}
\affiliation{Department of Physics, TU Dortmund University 44227 Dortmund, Germany}

\author{Jian-Xin Zhu}
\affiliation{Theoretical Division, Los Alamos National Laboratory, Los Alamos, New Mexico 87545, USA}
\affiliation{Center for Integrated Nanotechnologies, Los Alamos National Laboratory, Los Alamos, New Mexico 87545, USA}

\date{\today}

\begin{abstract}
    Future applications, such as quantum computation and sensing, require an ability to control quantum coherence and entanglement in many-electron systems. Unconventional superconductors are a prototypical type of correlated electron systems, which exhibit emergent behavior, resulting from quantum entanglement among interacting electrons. They also feature the competition of superconducting and antiferromagnetic phases. The interplay between these competing order parameters and their nonequilibrium response remain an interesting scientific question. We use time-dependent mean-field simulations of an effective Hubbard model, which captures the antiferromagnetic spin-density wave (SDW) and $d$-wave superconducting (DSC) orderings, subject to an external high-intensity, short-pulse laser field, which drives the system out of equilibrium. Our simulations include the back-action from the photoinduced current density due to the laser pulse. We find that at low applied fields, the order parameters obey a semiclassical linear response described by an AC conductivity at low field amplitudes, whereas at higher fields, they are driven far away from equilibrium, even long after the duration of the pulse, which may indicate a dynamical phase transition in response the laser field stimulus. In addition, at higher field intensities, we also observe higher harmonic generation, characterized by a broadband redistribution of spectral mass in the current emission towards higher frequencies, which saturates once the antiferromagnetic order has melted.
\end{abstract}

\maketitle

\section{Introduction}

The ability to control the electronic, magnetic, and structural orders of correlated electron systems on femtosecond time scales through intense light pulses has emerged as a frontier of modern condensed matter physics.
Ultrafast pump-probe spectroscopy provides a method to directly access the nonequilibrium dynamics of charge, spin, and lattice degrees of freedom in strongly correlated materials.
These techniques have enabled the observation of phenomena such as collective amplitude Higgs modes of ordered quantum states~\cite{matsunaga2013higgs, matsunaga2014light}, light-induced enhancement of superconductivity~\cite{hu2014optically, mankowsky2014nonlinear}, and photoinduced suppression (melting) of competing electronic orders~\cite{rohwer2011collapse, eichberger2010snapshots}.
In many high-$T_c$ superconductors, such as cuprates, the low-temperature phase diagram is dominated by the interplay between $d$-wave superconductivity (DSC) and spin-density-wave (SDW) order, which may manifest as simple antiferromagnetic ordering or in more complicated patterns such as magnetic stripes~\cite{lee2006doping, kivelson2003detect}.
Near optimal doping, these competing order parameters have similar energy scales, such that small variations in control parameters (such as carrier density, pressure, or applied field) can be used to tune the balance between the superconducting and magnetic phases~\cite{demler2001spin, lake2002antiferromagnetic, sachdev1999quantum}. Similar competing phenomena also occur in iron-based~\cite{fernandes2010competing, fernandes2014drives} and heavy fermion superconductors~\cite{kitaoka2005unconventional, white2015unconventional}.

Theoretically, there are two approaches to the nonequilibrium dynamics in systems with competing orders.
The first method is to employ phenomenological time-depended Ginzburg-Landau or two-fluid models, which have been used to model the coherent oscillations of the superconducting gap order parameter after a terahertz pulse~\cite{matsunaga2014light, tinkham2004introduction}.
Another method is to use a microscopic model of the system and simulate the dynamics resulting from the pulse using techniques such as dynamical mean-field theory~\cite{aoki2014nonequilibrium, werner2015field} or the time-dependent Bogoliubov-de Gennes (TD-BdG) equations of motion for superconductors~\cite{tsuji2009nonequilibrium, zhu2016bogoliubov,Schwarz2020}.
These methods have revealed how strong optical fields can either suppress or enhance the superconducting order parameters by driving the nonequilibrium pairing dynamics~\cite{littlewood1982amplitude, zhu2021ultrafast, fauseweh2020laser, Fauseweh_2025}.
However, a common limitation of most microscopic studies is that the external laser field is imposed as a fixed vector potential, neglecting effects from the electromagnetic back-action of induced currents.
While gauge-invariant formulations of superconducting electrodynamics exist~\cite{arseev2006theory}, and though nonlinear light-matter couplings have been considered~\cite{matsunaga2013higgs}, fully self-consistent microscopic Maxwell-BdG simulations are largely unexplored.

In this paper, we fill this gap by solving the TD-BdG equations for an effective $t$-$t'$-$U$-$V$ extended Hubbard model on a square lattice while simultaneously and self-consistently solving the Maxwell equations for the electromagnetic (EM) field.
We incorporate both the external pump field and the induced EM field into the Peierls phase factor of the hopping amplitudes, allowing us to explore both thin-film (few-layer) and bulk limits on an equal footing.
This framework makes it possible to benchmark the low-amplitude response against a semiclassical AC conductivity linear response model, identify crossover regimes in which the competing SDW and DSC orders are driven far from equilibrium, and predict experimentally observable signatures of this transition, namely higher harmonic generation (HHG) and shifting of spectral weight visible in the emitted current emission spectrum.

By considering the effect of the feedback in multiple regimes of thin films of varying thickness, as well as in a bulk limit, we find that the induced EM fields coming from the current density counteract the applied field, leading to suppressed dynamics, with the thicker samples leading to a stronger suppression of the applied field. We also find that at relatively low amplitudes of the laser pump pulse, the current density and order parameter oscillations follow a semiclassical linear response rule that can be described by an AC conductivity, which can successfully predict pulse parameters that lead to similar dynamics across a range of sample thicknesses. For very strong laser pulses, however, this linear approximation breaks down, with the system order parameters being driven far from equilibrium (and often to zero, in the case of the strongest pump pulses), which may be indicative of a dynamical phase transition due to the laser stimulus.
By examining the spectral density of the photoinduced current density, we observe HHG, characterized by peaks in the spectral density at odd multiples of the pulse frequency. In addition, as the system order parameters are destroyed by the laser pulse, we observe a broadband redistribution of the power spectrum away from the harmonic peaks, which is enhanced at higher pulse amplitudes.

The remainder of the paper is organized as follows:
In Sec.~\ref{sec:model_methods}, we introduce the extended Hubbard model Hamiltonian, the mean-field decoupling that yields the BdG equations, and the numerical scheme that we used to integrate the time-dependent BdG equation  when subjected to an ultrafast laser pulse field and include the self-consistent back-action. 
In Sec.~\ref{sec:results}, we present our main results, which demonstrate the evolution of the SDW and DSC order parameters for a broad range of pump amplitudes, dopings, and sample thicknesses.
We also extract a doping-dependent complex AC conductivity from low-amplitude pulses to model the linear response regime of the sample.
Finally, we analyze the current-emission spectra and find HHG and broadband spectral redistribution at large pump strengths.
We conclude in Sec.~\ref{sec:conclusion} by discussing some of the implications for ultrafast control of competing orders in cuprate-like superconductors and providing suggestions for extending this research in the future.

\section{Model and Methods}
\label{sec:model_methods}
In order to model the $d$-wave superconducting order and dynamics, we consider an effective $t$-$t'$-$U$-$V$ extended Hubbard model on a square lattice in two dimensions, which incorporates both antiferromagnetic spin-density wave and $d$-wave superconducting orderings~\cite{su2004phase, jiang2022enhancing, chen2023superconducting}:
\begin{equation}
    \label{eq:hamiltonian}
    \mcl{H} = -\sum_{i,j,\sigma}(t_{ij} + \mu\delta_{ij})c_{i\sigma}^\dagger c_{j\sigma} - \frac{V_d}{2}\sum_{i\neq j}n_in_j + U\sum_{i}n_{i\uparrow}n_{i\downarrow} \;.
\end{equation}
Here $c_{i\sigma}^\dagger$ ($c_{i\sigma}$) is the creation (annihilation) operator for an electron with spin $\sigma\in\{\uparrow, \downarrow\}$ at lattice site $i$, while $n_{i}$ ($n_{i\sigma}$) is the number operator for electrons at site $i$ (with spin $\sigma$). 
We take the hopping energy $t_\text{hop} = 150\,\text{meV}$ to be the characteristic energy scale of the Hamiltonian, and for concreteness we take the hopping integrals $t_{ij}$ to be $t = t_\text{hop}$ for nearest-neighbors and $t'=-0.3t_\text{hop}$ over next-nearest-neighbors, and zero otherwise.
Likewise, the onsite repulsion and attractive nearest-neighbor pairing interaction terms are taken to be $U=3t_\text{hop}$ and $V_d = t_\text{hop}$, respectively.
To model the $d$-wave superconductivity for the mean-field treatment, we have introduced a strong attractive nearest-neighbor interaction, which is also experimentally motivated by observations in one-dimensional cuprate chains~\cite{chen2021anomalously}.

We perform a mean-field approximation for the electron interaction terms, which leads to the Hamiltonian in the following form:
\begin{align}
    \label{eq:hamiltonian_MF}
    \mathcal{H}_{\text{MF}} = &-\sum_{i,j,\sigma}\biggl{[}t_{ij} + \delta_{ij}(\mu - U\ang{n_{i\bar{\sigma}}})\biggr{]}c_{i\sigma}^\dagger c_{j\sigma} \nonumber\\
    &\;+ \sum_{i\neq j} (\Delta_{ij} c_{i\uparrow}^\dagger c_{j\downarrow}^\dagger  + \Delta_{ij}^* c_{j\downarrow} c_{i\uparrow} ) + E_{\text{const.}},
\end{align}
where $\Delta_{ij} = V_d\ang{c_{i\uparrow}c_{j\downarrow}}$ is the potential for singlet pairing and the constant energy term $E_\text{const.}$ is given by
\begin{equation}
E_\text{const.} = \sum_{i \neq j}\frac{|\Delta_{ij}|^2}{V_d} - U\sum_{i}\ang{n_{i\uparrow}}\ang{n_{i\downarrow}} \;.
\end{equation}
To derive Eq.~(\ref{eq:hamiltonian_MF}), we have assumed a nearest-neighbor singlet pairing symmetry such that, for neighboring sites $i,j$, the only nonzero anomalous averages are of the form $\ang{c_{i\uparrow} c_{j\downarrow}}$ or $\ang{c_{i\downarrow} c_{j\uparrow}}$. We perform a Bogoliubov canonical transformation to diagonalize the Hamiltonian in terms of quasiparticle excitations~\cite{zhu2016bogoliubov}:
\begin{equation}
c_{i\sigma} = \sum_{n}^\prime(u_{i\sigma}^n\gamma_n - \sigma v_{i\sigma}^{n*}\gamma_n^\dagger) \;.
\end{equation}
In the above expression, the primed summation indicates a sum over positive energy excitations, where it is assumed the Hamiltonian is diagonalized as $\mathcal{H}_\text{MF} = \sum_n^\prime E_n\gamma_n^\dagger\gamma_n + E_g$.
Taking the commutators of the creation operators with the mean-field Hamiltonian and matching the coefficients of the quasiparticle operators gives the Bogoliubov-de Gennes (BdG) equations for this system, which can be simplified as the following set of matrix equations:
\begin{widetext}
\begin{subequations}
\begin{eqnarray}
    -\sum_j[t_{ij} + \delta_{ij}(\mu-U\ang{n_{i\downarrow}})] u_{j\uparrow}^n + \sum_j \Delta_{ij} v_{j\downarrow}^n &=& E_n u_{i\uparrow}^n\;,\\
    -\sum_j[t_{ij} + \delta_{ij}(\mu-U\ang{n_{i\uparrow}})] u_{j\downarrow}^n + \sum_j \Delta_{ij} v_{j\uparrow}^n &=& E_n u_{i\downarrow}^n\;,\\
    \sum_j[t_{ij}^* + \delta_{ij}(\mu-U\ang{n_{i\downarrow}})] v_{j\uparrow}^n + \sum_j \Delta_{ij}^* u_{j\downarrow}^n &=& E_n v_{i\uparrow}^n\;,\\
    \sum_j[t_{ij}^* + \delta_{ij}(\mu-U\ang{n_{i\uparrow}})] v_{j\downarrow}^n + \sum_j \Delta_{ij}^* u_{j\uparrow}^n &=& E_n v_{i\downarrow}^n\;.
\end{eqnarray}
\end{subequations}
\end{widetext}
Since the onsite Hubbard repulsion favors  antiferromagnetic ordering, it is convenient to use the magnetic unit cells, which contain $A$ and $B$ sites.
For concreteness, we work in a coordinate system in which the axes and momenta are aligned with the magnetic unit cell:
\begin{align*}
\hat{\mbf{X}} &= \frac{\hat{\mbf{x}} + \hat{\mbf{y}}}{\sqrt{2}}\;,\quad &\hat{\mbf{Y}} 
&= \frac{-\hat{\mbf{x}} + \hat{\mbf{y}}}{\sqrt{2}}\;;\\
K_x &= \frac{k_x+k_y}{\sqrt{2}}\;,\quad &K_y &= \frac{-k_x+k_y}{\sqrt{2}}\;.
\end{align*}

In momentum space, when assuming both $d_{x^2-y^2}$ pairing symmetry and antiferromagnetic order, the BdG equations become the following self-consistent set of matrix equations: 
\begin{equation}
H_{\mbf{K}}\Psi_{\mbf{K}}^n = E_{\mbf{K}}^n\Psi_{\mbf{K}}^n\;, 
\end{equation}
where
\begin{widetext}
\[
    H_{\mbf{K}} = \begin{bmatrix}
        \frac{UM}{2} - \mu' + \ve_{2}(\mbf{K}) & \ve_{1}(\mbf{K}) & 0 & -\Delta_\mbf{K} \\
        \ve_{1}(\mbf{K}) & -\frac{UM}{2} - \mu' + \ve_{2}(\mbf{K}) & -\Delta_\mbf{K} & 0 \\
        0 & -\Delta_\mbf{K}^* & \frac{UM}{2} + \mu' - \ve_{2}(\mbf{K}) & -\ve_{1}(\mbf{K}) \\
        -\Delta_\mbf{K}^* & 0 & -\ve_{1}(\mbf{K}) & -\frac{UM}{2} + \mu' - \ve_{2}(\mbf{K}) \\
    \end{bmatrix},\qquad
    \Psi_{\mbf{K}}^n = \begin{bmatrix}
        u_{\mbf{K}A\uparrow}^n \\ u_{\mbf{K}B\uparrow}^n \\ v_{\mbf{K}A\downarrow}^n \\ v_{\mbf{K}B\downarrow}^n
    \end{bmatrix}.
\]
\end{widetext}

\begin{figure}
    \centering
    \includegraphics[width=0.95\linewidth]{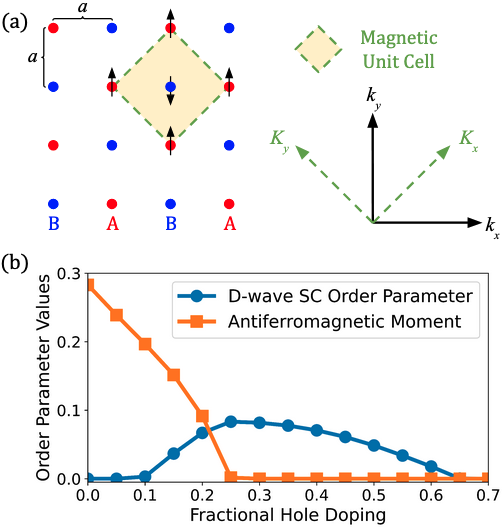}
    \caption{(a) A schematic drawing of the real-space and magnetic lattice, with a magnetic unit cell highlighted. We use wavevectors $\mbf{K}$ which are aligned with the magnetic unit cell. (b) The $d$-wave superconducting (DSC) and antiferromagnetic spin-density wave (AFM) order parameters as functions of hole doping for $k_BT = 0.01$.}
    \label{fig:op_plot_tkb001}
\end{figure}

In the Hamiltonian matrix,
the nearest-neighbor and next-nearest-neighbor components of the single-particle normal-state energy dispersion relation $\ve_1(\mbf{K})$ and $\ve_2(\mbf{K})$, are given in our chosen coordinate system (Fig.~\ref{fig:op_plot_tkb001}a) by

\begin{equation}
    \ve_1(\mbf{K}) = -4t\cos\left(\frac{aK_x}{\sqrt{2}}\right)\cos\left(\frac{aK_y}{\sqrt{2}}\right)\;,
\end{equation}
\begin{equation}
    \ve_2(\mbf{K}) = -2t'\left[\cos\left(\sqrt{2}aK_x\right) + \cos\left(\sqrt{2}aK_y\right)\right].
\end{equation}
respectively.
The DSC gap 
$\Delta_\mbf{K}=\Delta_{d} f_{d}(\mathbf{K})$ with  
\begin{equation}
\Delta_{d}=- \frac{V_d}{N_L}\sum_{\mbf{K'}}f_d(\mbf{K}')\ang{c_{-\mbf{K}'\downarrow A}c_{\mbf{K}'\uparrow B} + c_{-\mbf{K}'\downarrow B}c_{\mbf{K}'\uparrow A}}\;,
\end{equation}
and 
$f_d(\mbf{K}) = \sin\left(aK_x/\sqrt{2}\right)\sin\left(aK_y/\sqrt{2}\right)$ is the pairing function for $d_{x^2-y^2}$ symmetry in this coordinate system. Here $N_L$ is the number of lattice sites.
The effective chemical potential term $\mu'$ with
\begin{equation}
\mu' = \mu - \frac{U}{4N_L}\sum_{\mbf{K}\sigma}\ang{c_{\mbf{K}\sigma A}^\dagger c_{\mbf{K}\sigma A} + c_{\mbf{K}\sigma B}^\dagger c_{\mbf{K}\sigma B}}
\end{equation}
incorporates a constant offset equal to the average electron occupation number per spin state, and is therefore made made distinct from the original value of $\mu$. Finally, the antiferromagnetic (AFM) moment $M$ order parameters, is given by
\begin{equation}
    M = \frac{1}{2N_L} \sum_{\mbf{K}\sigma}\sigma\ang{c_{\mbf{K}\sigma A}^\dagger c_{\mbf{K}\sigma A} - c_{\mbf{K}\sigma B}^\dagger c_{\mbf{K}\sigma B}}\;.
\end{equation}

The equilibrium values of the order parameters were computed self-consistently for a $400\times 400$ lattice at temperature $k_BT=0.01 t_\text{hop}$.
The order parameters as a function of the fractional hole doping ($1-n$) are shown in Fig.~\ref{fig:op_plot_tkb001}(b).
In this work, we focus our analysis on the filling value $n=0.80$ (fractional hole doping of 0.2). In this doping regime, the competing phase of the equilibrium system is captured with both order parameters of similar size. 
We also examined the dynamics for the system with filling values of $n=0.95$ and $0.65$, which capture the phases where the AFM order parameter and DSC order parameter are dominant, respectively.
We found qualitatively similar behavior in both of these other doping regimes, and analogous plots to the ones we show here can be found in the Supplemental Material (SM)~\cite{supplemental_materials}.

To examine the time dependence of the system under the laser stimulus, we use the well-established Peierls phase factor $t_{ij}\to t_{ij}\exp(-ie\mbf{A}\cdot(\mbf{r}_i-\mbf{r}_j)/\hslash)$ to incorporate the coupling of electrons with the electromagnetic field via the vector potential $\mbf{A}(t)$ of the laser field in $H_\mbf{K}$, with $\mbf{E}(t)=-\partial_t \mbf{A}(t)$. Here $-e\;(e>0)$ represents the electron charge.
The quasiparticle wavefunction $\Psi_\mbf{K}$ is then integrated using the time-dependent Schr\"odinger equation, with the BdG matrices $H_\mathbf{K}(t)$ updated at each timestep:
\begin{equation}
i\hslash\frac{\partial\Psi_{\mbf{K}}(t)}{\partial t} = H_{\mbf{K}}(t)\Psi_{\mbf{K}}(t)\;.
\end{equation}
In our study, the electric field was chosen to be polarized along the $\hat{\mathbf{X}}$-axis (aligned with the magnetic unit cell). 
This polarization direction is aligned with the nodal direction of the $d_{x^2-y^2}$ pairing function, though we also observed similar dynamics for laser fields polarized along the antinodal direction (the $\hat{\mbf{X}}+\hat{\mbf{Y}}$ direction, aligned with the lattice).
We chose the vector potential to be a cosine wave of frequency $\omega_p$ modulated by a Gaussian envelope with width $\tau_d$, which encompasses approximately $\omega_p\tau_d$ optical cycles:
\begin{equation}
A(t) = A_0\cos(\omega_pt)\exp\left(-\frac{t^2}{2\tau_d^2}\right) \;.
\end{equation}
In addition to the external electromagnetic field from the laser pulse, there is also an induced field from the photoinduced current density within the sample, which can be calculated using the Maxwell wave equation for the vector potential:
\begin{equation}
\label{eq:maxwell}
\left[\nabla^2 - \frac{1}{c^2}\frac{\partial^2}{\partial t^2}\right]\mathbf{A}^\text{ind} = -\mu_0\mathbf{J}\;.
\end{equation}
Here $\mu_0$ is the magnetic permeability of free space.
Due to the in-plane translational invariance of the system, we treat the system as having a sheet of current density equal to the spatial average across all sites, thus removing the in-plane spatial dependence.
To incorporate the back-action effect, we considered two limits of the sample thickness.
If the number of layers in the sample goes to infinity such that we probe the bulk properties of the material, then the spatial dependence of the induced field is negligible~$(\nabla^2\mbf{A}^\text{ind} = 0)$. In this case, Eq.~(\ref{eq:maxwell}) reduces to
\begin{equation}
\frac{\partial^2\mbf{A}^\text{ind}}{\partial t^2} = \frac{\mbf{J}(t)}{\ve_0}\;.
\end{equation}
In the above expression, $\ve_0 = 1/(\mu_0c^2)$ is the permittivity of free space.
$\mbf{A}^\text{ind}$ can also be directly calculated from Eq.~(\ref{eq:maxwell}) using the retarded current density \cite{griffiths2023introduction}:
\begin{equation}
    \label{eq:green_function}
    \mathbf{A}^\text{ind}(\mbf{r}, t) = \frac{\mu_0}{4\pi}\int d^3\mbf{r}'\frac{\mbf{J}(\mbf{r}',t-|\mbf{r}-\mbf{r}'|/c)}{|\mbf{r}-\mbf{r}'|}\;.
\end{equation}
Suppose now that $\mbf{J}(\mbf{r}, t)$ is spatially uniform in the $x$-$y$-plane and localized within the superconductor ($z\in [0, n_Lc_0]$), and zero everywhere else. Evaluating the induced field $\mbf{A}^\text{ind}(z_0,t)$, we obtain
\begin{equation}
    \label{eq:potential}
    \mbf{A}^\text{ind}(z_0,t)=\frac{\mu_0c}{2}\int_{0}^\infty d\tau \int_{0}^{n_Lc_0}dz\,\mbf{J}\left(t - \tau - \frac{|z-z_0|}{c}\right)\;,
\end{equation}
where $n_L$ is the number of layers, and $c_0$ is the inter-layer spacing.
If the sample is very thin and only contains a few layers, we can integrate out the $z$-axis in 
Eq.~(\ref{eq:potential}) and treat the system as only having a 2D current density.
This is a good approximation if the timescale of current density fluctuations is much larger than the plane wave propagation time between layers.
The relevant timescale for current density fluctuations is the inverse of the pulse frequency $1/\omega_p$, and the propagation time between $n_L$ layers is $n_Lc_0/c$.
Taking the pulse frequency to be $\omega_p = 0.1t_\text{hop}/\hslash$, and using a lattice spacing of $a=0.5\,\text{nm}$, we can see that the thin-film limit is accurate if
\begin{equation}
n_L\ll \frac{c}{c_0\omega_p} \approx 10^4\;.
\end{equation}
In this case, $\mbf{J}(t-\tau-|z-z_0|/c)\approx \mbf{J}(t-\tau)$, and the induced field throughout the sample can be calculated as
\begin{equation}
\label{eq:potential_approx}
\mbf{A}^\text{ind}(t) \simeq \frac{\mu_0n_Lc_0c}{2}\int_0^\infty d\tau\, \mbf{J}(t-\tau)\;.
\end{equation}
The total field, which gets incorporated into the Peierls phase, is taken to be the sum of the external (pulse) field and the induced field from the current density.
The current density within a layer of the superconductor can be calculated by applying Ehrenfest's theorem to the average electric dipole moment per unit volume:
\begin{eqnarray}
    \label{eq:current_density}
    \mathbf{J}(t) &=& \frac{n_L}{V}\frac{d\!\ang{\mathbf{p}}}{dt}\nonumber \\
    &=& \frac{1}{2N_La^2c_0}\frac{-e}{i\hslash}\sum_{i}[\ang{n_i\mathbf{r}_i},\mathcal{H}]\nonumber\\
    &=& \frac{-e}{2i\hslash N_L^2c_0}\sum_{ij,\sigma}t_{ij}\ang{c_{j\sigma}^\dagger c_{i\sigma}}\left(\mathbf{r}_j - \mathbf{r}_i\right)\;.
\end{eqnarray}
In the above expression, $V$ is the total sample volume,  For concreteness, and in analogy with the layered cuprates we take $c_0 = 3a$ in this paper.

Unless explicitly stated (the curves labeled as ``no feedback''), the induced EM field from the back-action is included in all of our calculations.
For all the sample thicknesses we analyzed, the propagation time for EM fields through the sample is much shorter than the relevant timescale of the system, such that each layer is subject to approximately the same applied and induced fields.
Since the system dynamics are much slower than the propagation time, the multi-layer systems are modeled by a single layer with an effective induced field which is given by Eq.~(\ref{eq:potential_approx}).
This limit is also consistent with our analysis of the photoinduced current density power spectra, which has negligible support in frequencies comparable to the inverse propagation time $c/n_Lc_0$.

\section{Results}
\label{sec:results}

\subsection{Order Parameter Dynamics}

Without loss of generality, we examined pulses containing $5$ optical cycles, for parameters $\omega_p = 0.1, \tau_d = 50$, across three different values for the electron filling: $n=0.65$, $0.80$, and $0.95$. 
We initially considered varying the magnitude $A_0\in[0.10, 2.50]$ of the vector potential (units of $\hslash/ea$) for a sample with a fixed thickness, which we took to be 5 layers for concreteness.
These pulse parameters are well within regimes that can be achieved experimentally.
Given the characteristic hopping energy $t_\text{hop} = 150\text{ meV}$, the characteristic timescale for the system is $\tau_0 = \hslash/t_\text{hop} \approx 4.4\text{ fs}$, corresponding to a full duration at half maximum of $520 \text{ fs}$ and a laser frequency of $\omega_p/2\pi = 3.6\text{ THz}$.
Likewise, taking a typical lattice spacing of $a=0.5\text{ nm}$ gives a maximum peak electric field amplitude (for $A_0 = 2.5\hslash/ea$) of $E_0 = 7.2\times 10^5 \text{ V/cm}$ and laser intensity $I_0 = \epsilon_0 cE_0^2 = 1.37\times 10^{9} \text{ W/cm}^2$.

\begin{figure}
    \centering
    \includegraphics[width=0.95\linewidth]{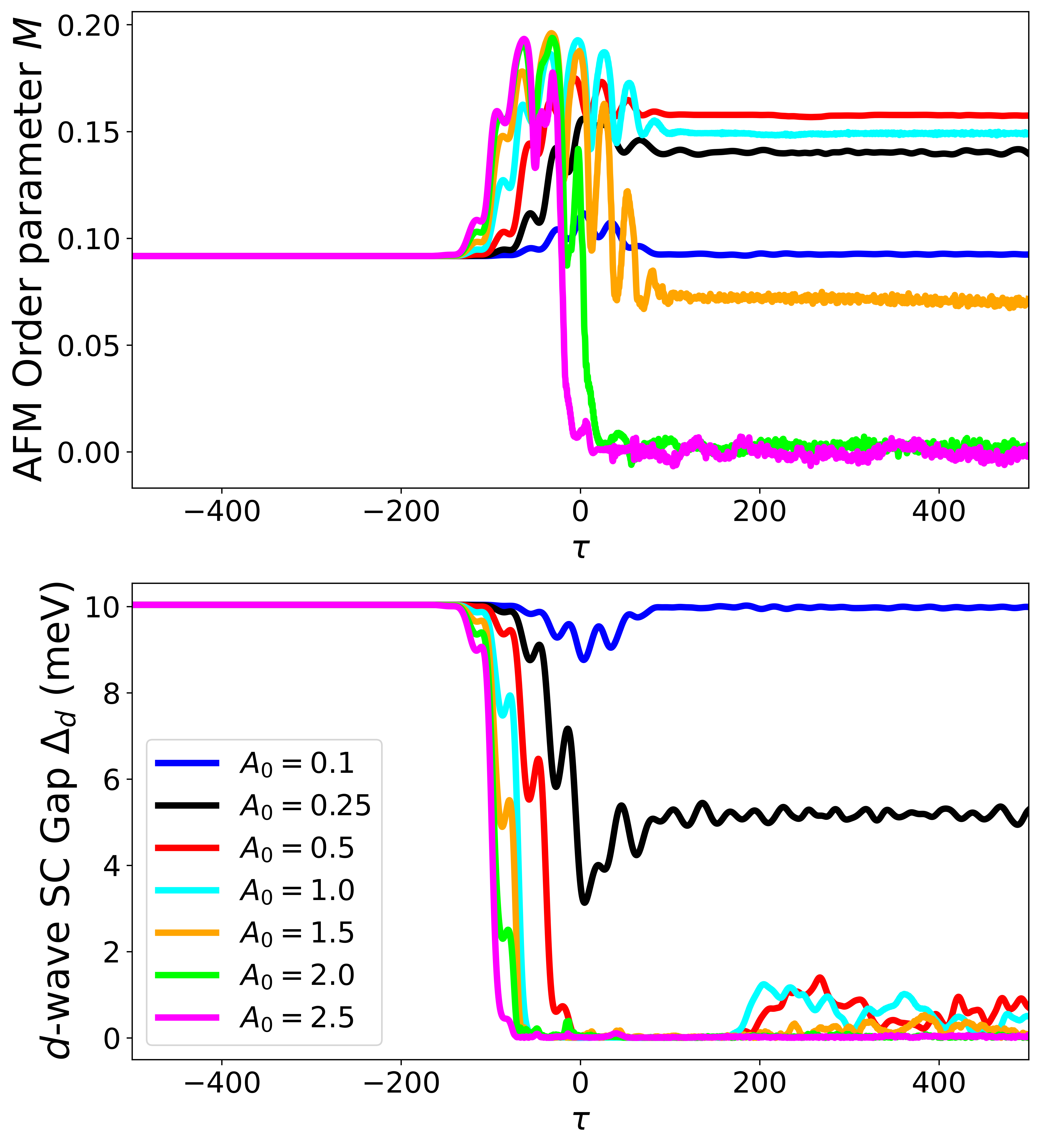}
    \caption{The $d$-wave superconducting (DSC) and antiferromagnetic spin-density wave (AFM) order parameters during and after a laser pulse for several pulse amplitudes for a filling factor of $n=0.80$ in a sample with $n_L=5$ layers.}
    \label{fig:n080_varying_amplitudes}
\end{figure}

\begin{figure}
    \centering
    \includegraphics[width=0.95\linewidth]{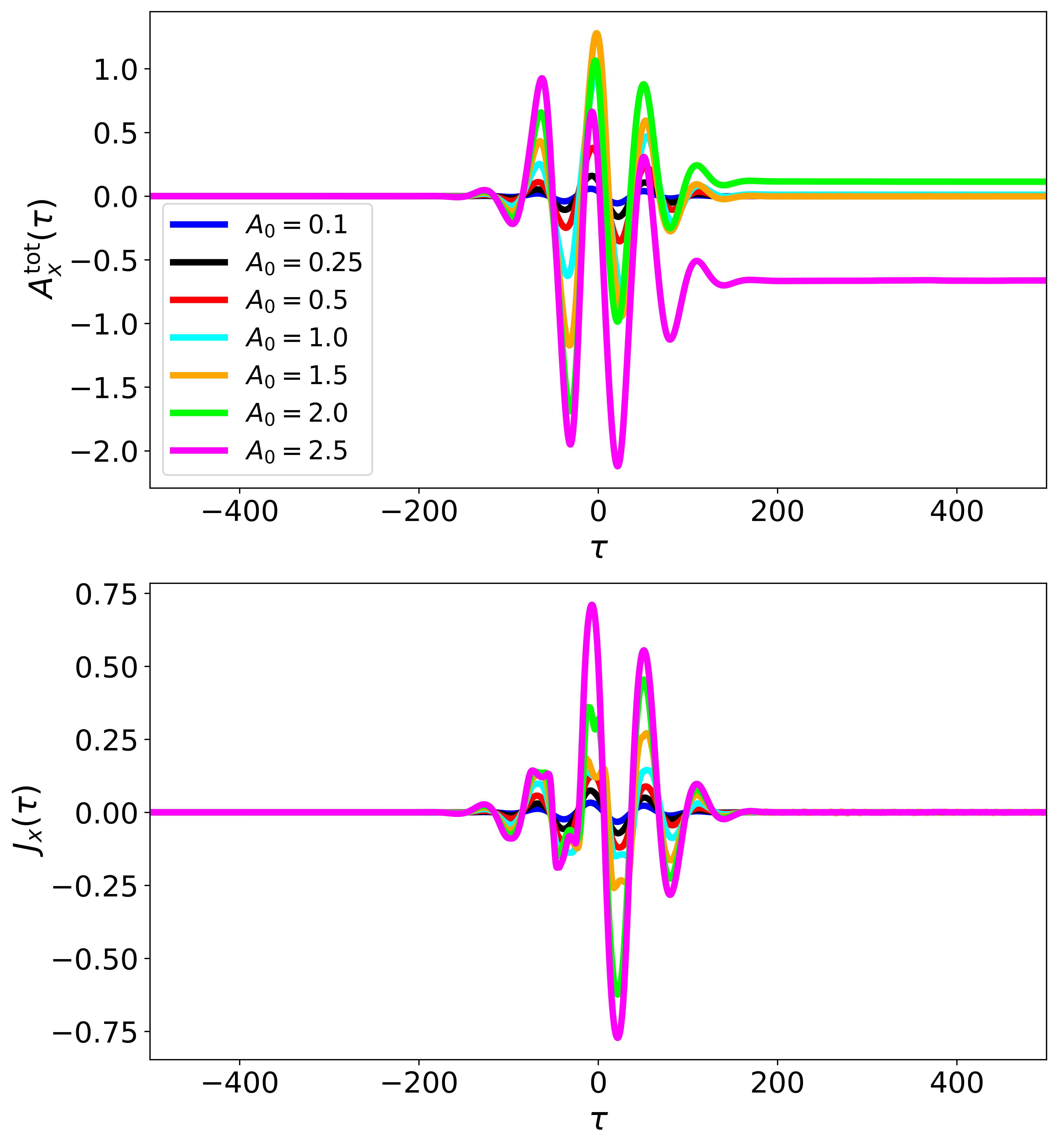}
    \caption{The total field $\mbf{A}^\text{tot} = \mbf{A}^\text{ext} + \mbf{A}^\text{ind}$ and current density $\mbf{J}(t)$ during and after a laser pulse for several pulse amplitudes for a filling factor of $n=0.80$ in a sample with $n_L=5$ layers.}
    \label{fig:n080_varying_amplitudes_current}
\end{figure}

Our results for the competing regime ($n=0.80$) are shown in Fig.~\ref{fig:n080_varying_amplitudes}.
We can see that at low field amplitudes (the $A_0 = 0.10$ trace), both the AFM and DSC order parameters deviate away from equilibrium during the pulse, but return to their equilibrium value afterwards, with small oscillations about the equilibrium.
In addition, we find that the $d$-wave superconducting gap is decreased during the pulse for small amplitudes, while the AFM order parameter is similarly increased, with both oscillations being in phase with one another.
For higher field amplitudes, we find that the order parameters are irreversibly driven away from equilibrium.
Once again, we can see that for intermediate field amplitudes ($A_0 = 0.25$, $0.5$, and $1.0$) there is a decrease in $\Delta_d$ corresponding with a simultaneous increase in $M$, with both order parameters settling on a value away from equilibrium, with the DSC order parameter being driven near zero by the pulse.
Notably, we find that neither order parameter returns fully to equilibrium once it is driven away by the pulse, at least during the timescales that we studied here, implying that the system is driven to a qualitatively different regime, with different values for the order parameters (in this case, the order parameters end up being similar to those found in the equilibrium state of the same material, but with a higher electron filling factor, as in the underdoped regime, which is also visible in the collapse of the superconducting state).
Finally, for very high field amplitudes ($A_0 \geq 1.5$), we can see that both order parameters are eventually suppressed by the pulse, with the AFM order parameter also being driven to zero for the two highest pulse amplitudes.
As a consistency check, plots of the $x$ components of the total field $\mbf{A}^\text{tot}$ and the current density $\mbf{J}(t)$ are shown in Fig.~\ref{fig:n080_varying_amplitudes_current}.
As expected, both the total EM field $\mbf{E}^\text{tot} = -\partial_t\mbf{A}^\text{tot}$ and the current density $\mbf{J}(t)$ go to zero after the pulse.
We see similar dynamics for both the overdoped and underdoped regimes, with the DSC and AFM order parameters (respectively, the only order parameters which are nonzero) undergoing small fluctuations near their equilibrium value before oscillating about their initial value for small pump intensities, and being permanently driven below their equilibrium values toward zero for higher pulse intensitites.

\begin{figure}
    \centering
    \includegraphics[width=0.95\linewidth]{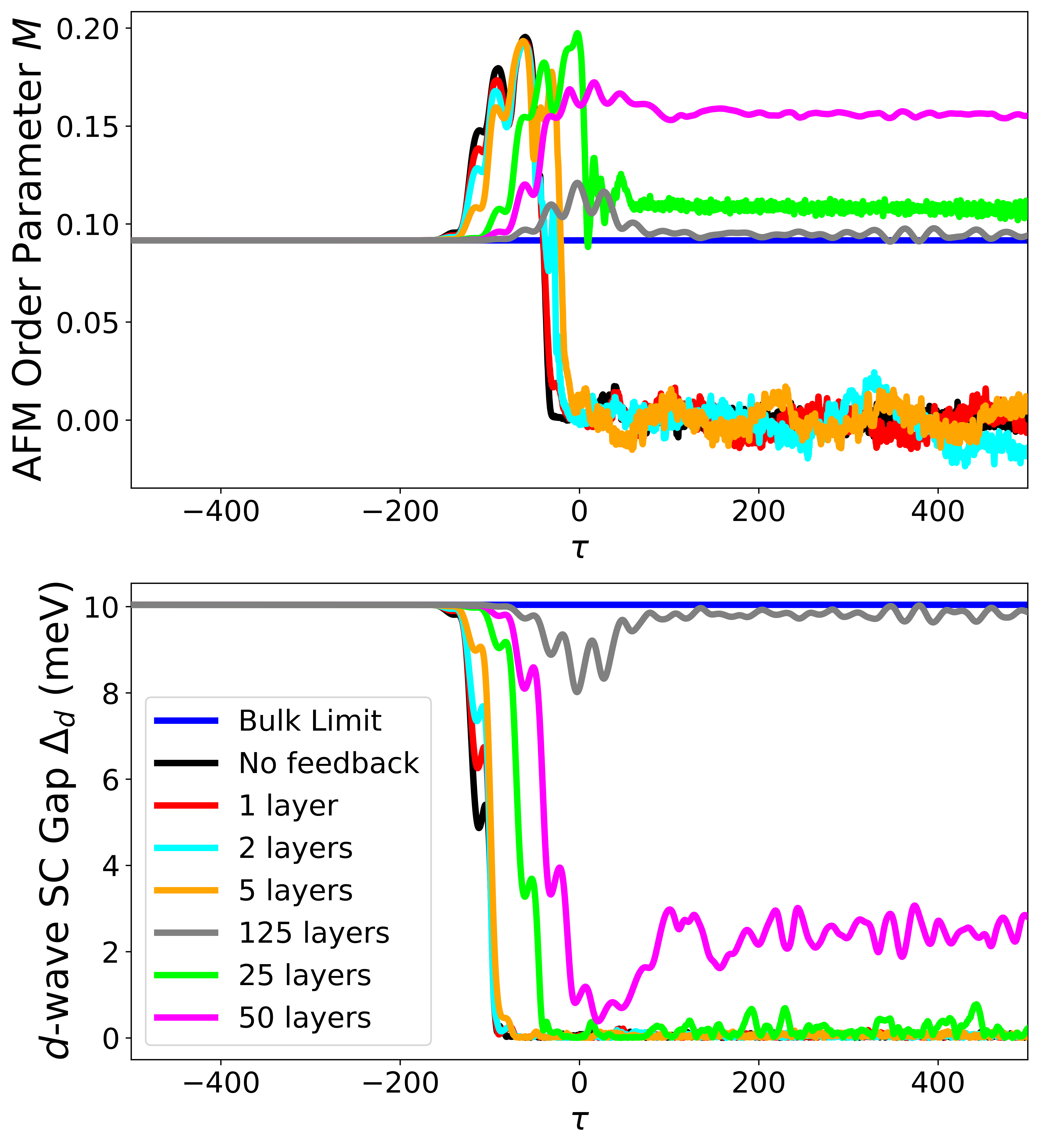}
    \caption{Order parameters during and after a laser pulse of fixed amplitude $A_0=2.50$ at a filling factor of $n=0.80$ in samples with a varying number of layers. For comparison, we have also included plots where there is no feedback effect, as well as the ``bulk limit''.}
    \label{fig:n080_varying_layers}
\end{figure}

As a next comparison, we considered a fixed field amplitude $A_0=2.50$ for varied sample thicknesses, for a number of layers between $n_L=1$ and 125 (Fig.~\ref{fig:n080_varying_layers}).
We also compared the dynamics to those in the bulk limit, as well as for the case where the back-action from the photoinduced current density was ignored, as a point of comparison for the strength of the back-action effect on the system dynamics.
We find that the back-action effect works to counteract the applied field, reducing the induced current overall, as well as the deviations in the order parameters.
Comparing to Eq.~(\ref{eq:potential_approx}), as the sample thickness increases and approaches the bulk limit, the proportionality constant between the photoinduced current density and the vector potential increases as well, resulting in a stronger effective coupling between the current density and the induced vector potential.
In this limit, the applied field is almost entirely canceled out by the induced field from the current.
In this case, the order parameters undergo very small oscillations near their equilibrium values, and we find that the induced current can be predicted using a semiclassical model with an AC conductivity at low field amplitudes.
At high field amplitudes, this semiclassical model breaks down, with the order parameters once again being irreversibly deformed from their equilibrium values.

\begin{figure}
    \centering
    \includegraphics[width=0.95\linewidth]{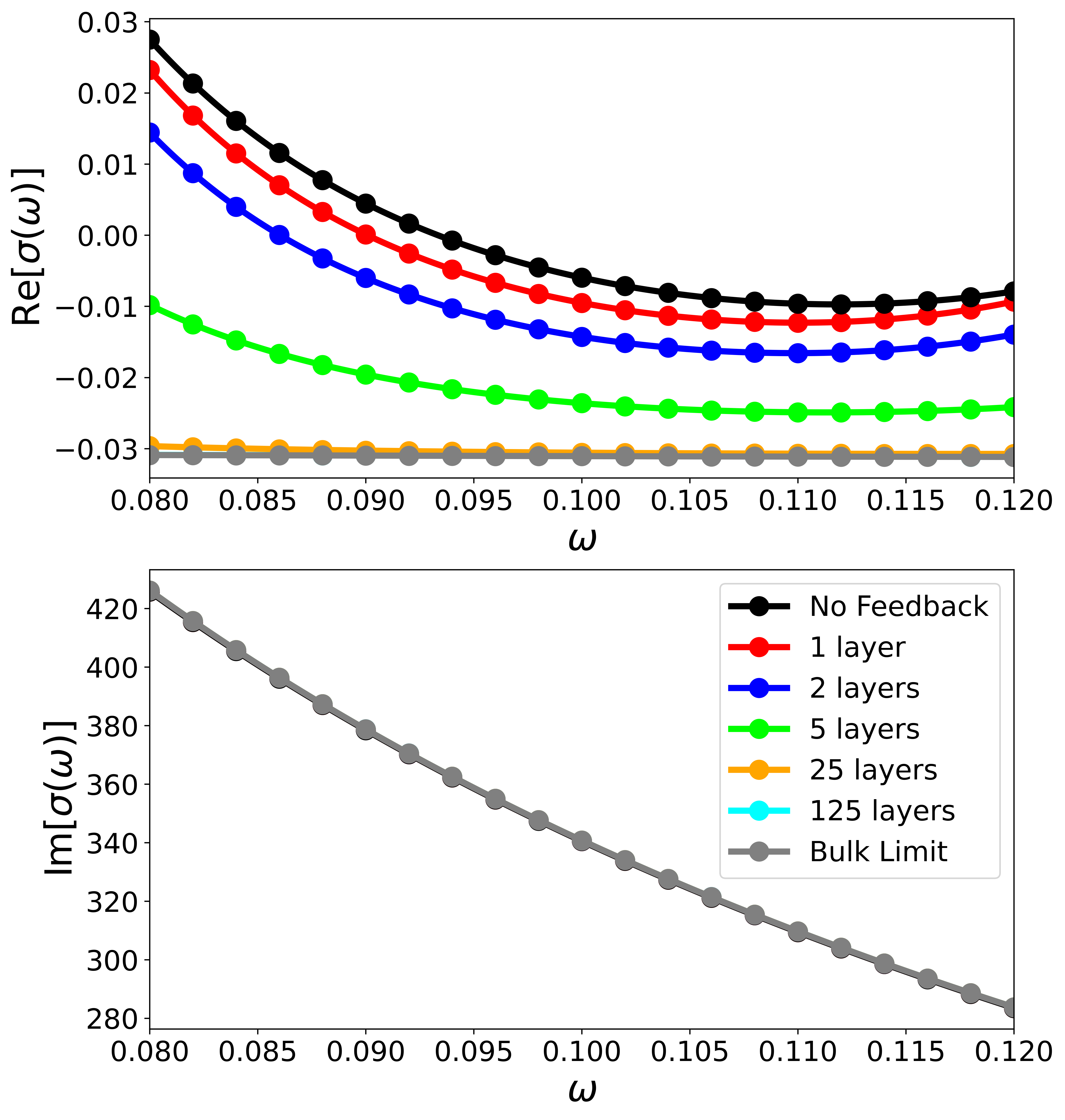}
    \caption{AC conductivity calculated from a low amplitude pulse ($A_0 = 0.01$) for various sample thicknesses in an ``optimally doped'' sample ($n=0.80$). The seven curves are overlaid in the bottom panel.}
    \label{fig:plot_conductivity_n080}
\end{figure}

Motivated by the fact that the order parameter dynamics appear to be similar across different pulse and doping regimes (compare for instance the dynamics for $A_0 = 0.1$ in the $5$-layer sample in Fig.~\ref{fig:n080_varying_amplitudes} and those for $A_0 = 2.5$ in the 125-layer sample in Fig.~\ref{fig:n080_varying_layers}), we considered a semiclassical model for the current density described by a complex AC conductivity $\sigma(\omega)$.
In particular, given a particular value of $\sigma$, as well as a total field $\mbf{A}^\text{tot}(\omega)$, the Fourier component of the classical current density at frequency $\omega$ is given by
\[
\mbf{J}(\omega) = \sigma \mbf{E}^\text{tot}(\omega) = i\omega\sigma \mbf{A}^\text{tot}(\omega).
\]
Thus, by calculating the Fourier transforms of the total vector potential and of the current density for a given pulse, we can obtain an estimate for the frequency-dependent complex AC conductivity of the system, which can be used to reproduce the observed current density.
To calculate this value, we examined the total field and current density for very low amplitude pulses, with an external field amplitude of $A_0 = 0.01$, across several values for the layer thickness.
The results of one such calculation for samples with $n=0.80$ are shown in Fig.~\ref{fig:plot_conductivity_n080}.
We can see from this figure that estimates for the conductivity were mostly independent of the sample thickness, with only a slight dependence that mainly showed up in the (comparatively small) real part of the conductivity.
Likewise, we can see that the conductivity is roughly inversely proportional to the frequency, which also matches calculations that we performed with smaller ($\omega_p = 0.05$) and larger ($\omega_p = 0.20$) pulse frequencies.
We also observed in the low-field regime that the current density has a phase difference of nearly $\pi/2$ compared to the electric field (or a phase difference of nearly $\pi$ relative to the vector potential---a plot showing this phase relation is presented in the SM~\cite{supplemental_materials}). This matches our calculations of the AC conductivity, which is, across all the doping regimes that we examined, dominated by its large imaginary component. 

\begin{figure}
    \centering
    \includegraphics[width=0.95\linewidth]{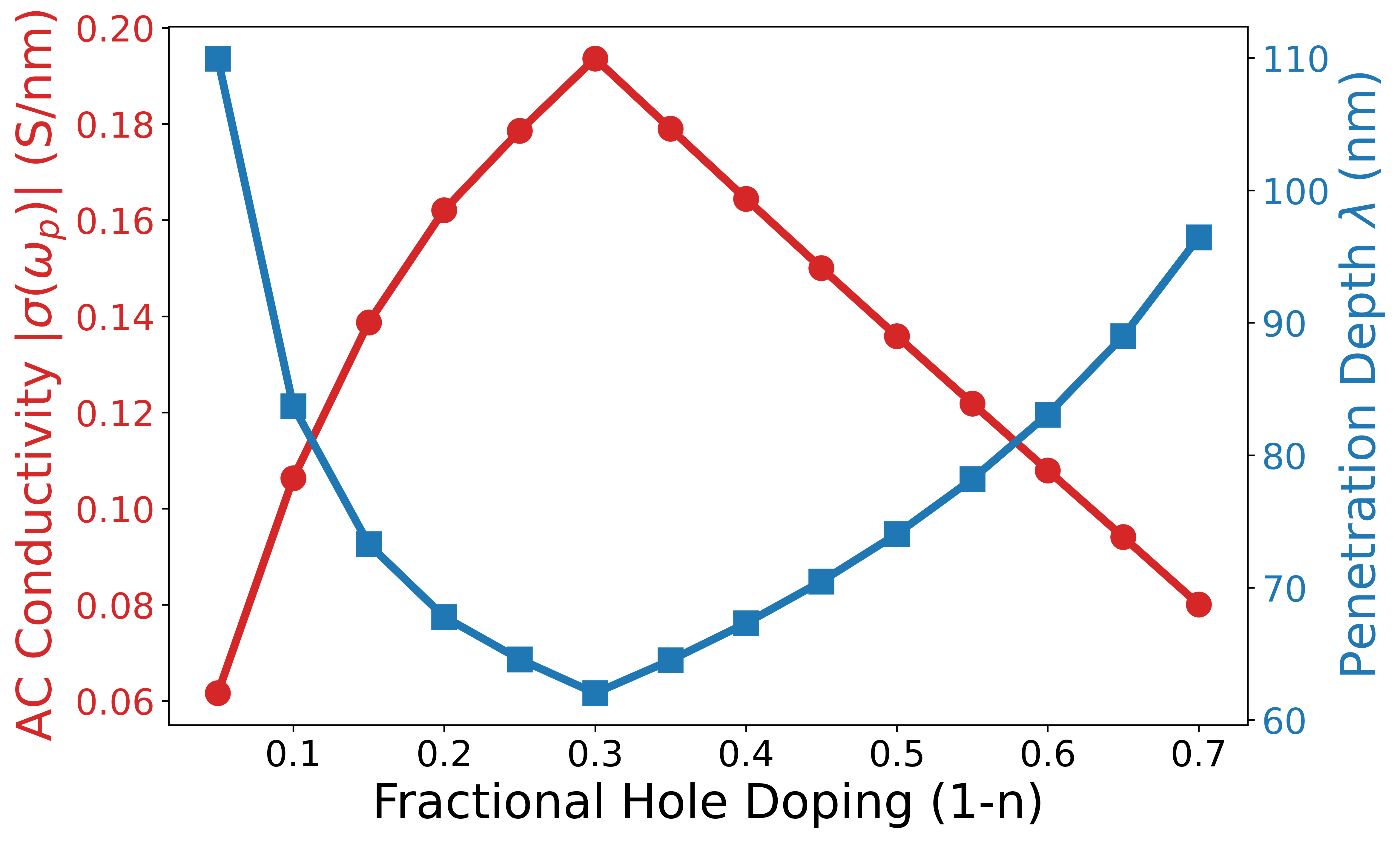}
    \caption{The magnitude of the AC conductivity $\sigma(\omega_p)$ for $\omega_p=0.10$ (red circles) and penetration depth $\lambda$ (blue squares) calculated from low amplitude pulse ($A_0 = 0.01$) for various filling fractions $n$.}
    \label{fig:plot_sigma}
\end{figure}

From $\sigma(\omega)$, it is also possible to determine the penetration depth $\lambda$ of a classical plane wave of frequency $\omega$, which is given by
\begin{equation}
\lambda = \frac{c}{\omega}\operatorname{Im}\left[\sqrt{1 + \frac{i\sigma}{\ve_0\omega}}\right]^{-1}.
\end{equation}
The magnitude of the AC conductivity and the penetration depth for a range of doping fractions is shown in Fig.~\ref{fig:plot_sigma}.
Interestingly, we can see that the magnitude of the AC conductivity is maximal around $n=0.75$, with a nearly linear dropoff afterward.
Likewise, the penetration depth is minimized for $n=0.75$, though the maximum penetration depth (achieved for $n=0.95$) is only around $70c_0\approx 110\text{ nm}$.
Due to this short penetration depth, it appears as if the approximation that the electronic response for the whole sample can be modeled from the single-layer response is not accurate, especially in the limit as $n_L\to\infty$.
In particular, this implies that the ``bulk limit'', which assumes that the region of interest in the sample is very far from the sample boundaries, is not well motivated, as we would not expect the pulse to penetrate that deep into the sample.

Even still, assuming an ohmic response we can calculate the relationship between the Fourier component of the external field and that of the current density, in both the bulk and thin-film limits:
\begin{equation}
    \label{eq:linear_response}
    i\omega \frac{\mbf{A}^\text{ext}(\omega)}{\mbf{J}(\omega)} = \begin{cases}
    \frac{1}{\sigma} - \frac{1}{i\ve_0\omega}, & \text{bulk limit};\\\frac{1}{\sigma} - \frac{n_Lc_0}{2\ve_0c}, & \text{thin-film limit}.
    \end{cases}
\end{equation}
This relation can be used, at least in the low field limit, to predict the electronic response for different pulse profiles.
More concretely, given an external field with amplitude $A_0$ which produces a current density $\mbf{J}(\tau)$ for a given sample thickness, by matching the values of $\mbf{J}$, we can determine a pulse amplitude $A$ that should give approximately the same electronic response for a different sample thickness (or in the limit of no feedback as $n_L\to 0$).
Since this relation assumes a single-frequency source, if we only use it to predict pulse amplitudes with similar responses, we will not match the current response exactly since our simulated laser fields are not monochromatic, and different sample thicknesses result in different relative phases between $\mbf{J}$ and $\mbf{A}^\text{ext}$ arising from different interaction strengths.

\begin{figure}
    \centering
    \includegraphics[width=0.95\linewidth]{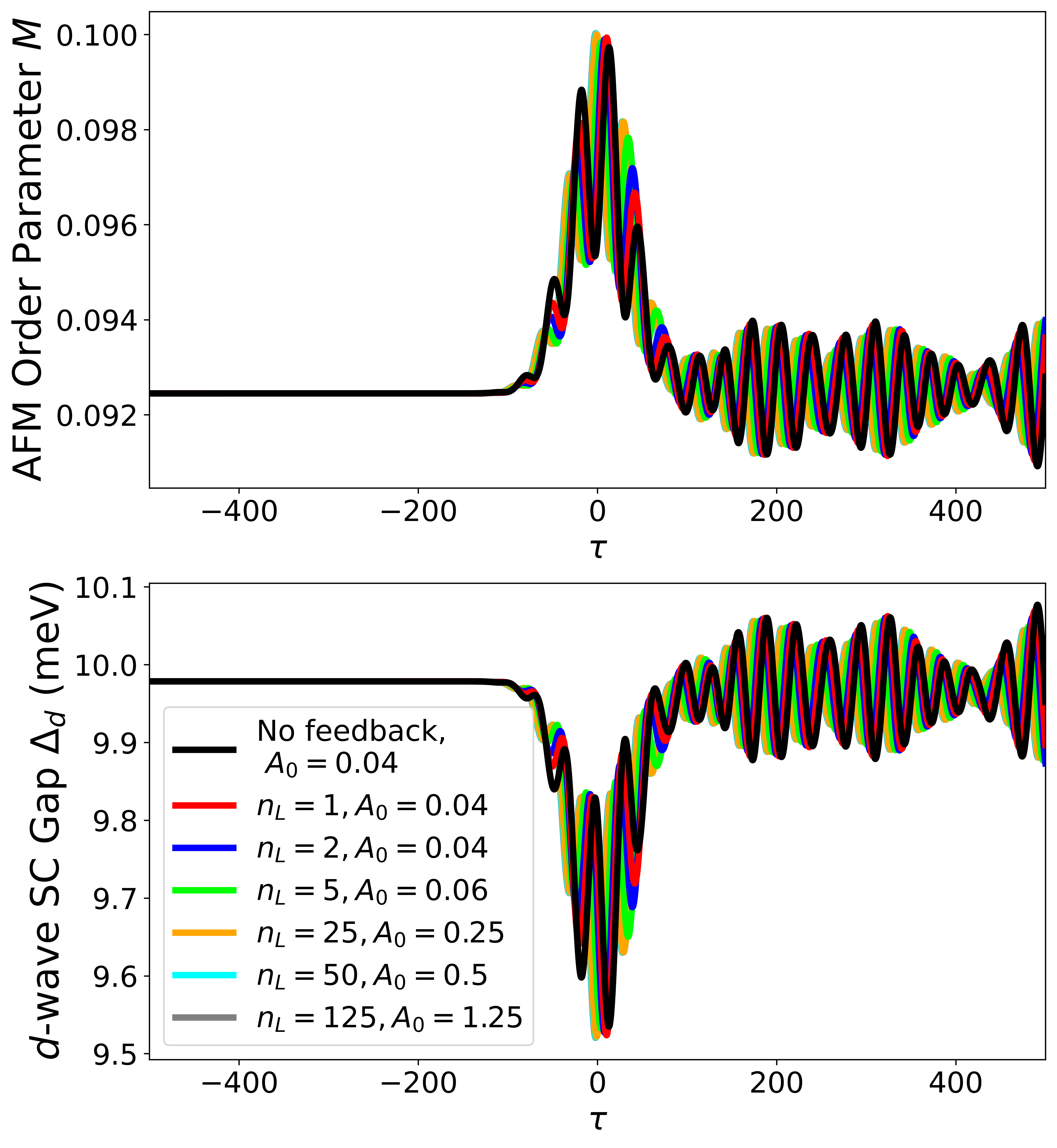}
    \caption{Order parameters during and after a laser pulse for several pulse amplitudes for a filling factor of $n=0.80$ in samples with a varying number of layers, with the pulse amplitudes chosen using Eq.~(\ref{eq:linear_response}) to attempt to match an amplitude of $A_0 = 1.25$ in a sample with 125 layers. For comparison, we have also included a plot where there is no feedback effect.}
    \label{fig:n080_linear_response}
\end{figure}

Nonetheless, as we can see from Fig.~\ref{fig:n080_linear_response}, for relatively low pulse amplitudes (here the pulses were calibrated to match an amplitude of $A_0 = 1.25$ in a sample with $n_L=125$), this linear response analysis successfully predicts pulse parameters that have very similar current densities and order parameter responses, with the traces of each of the order parameters all following approximately the same envelope, just with a small phase difference between each of the plots.

\begin{figure}
    \centering
    \includegraphics[width=0.95\linewidth]{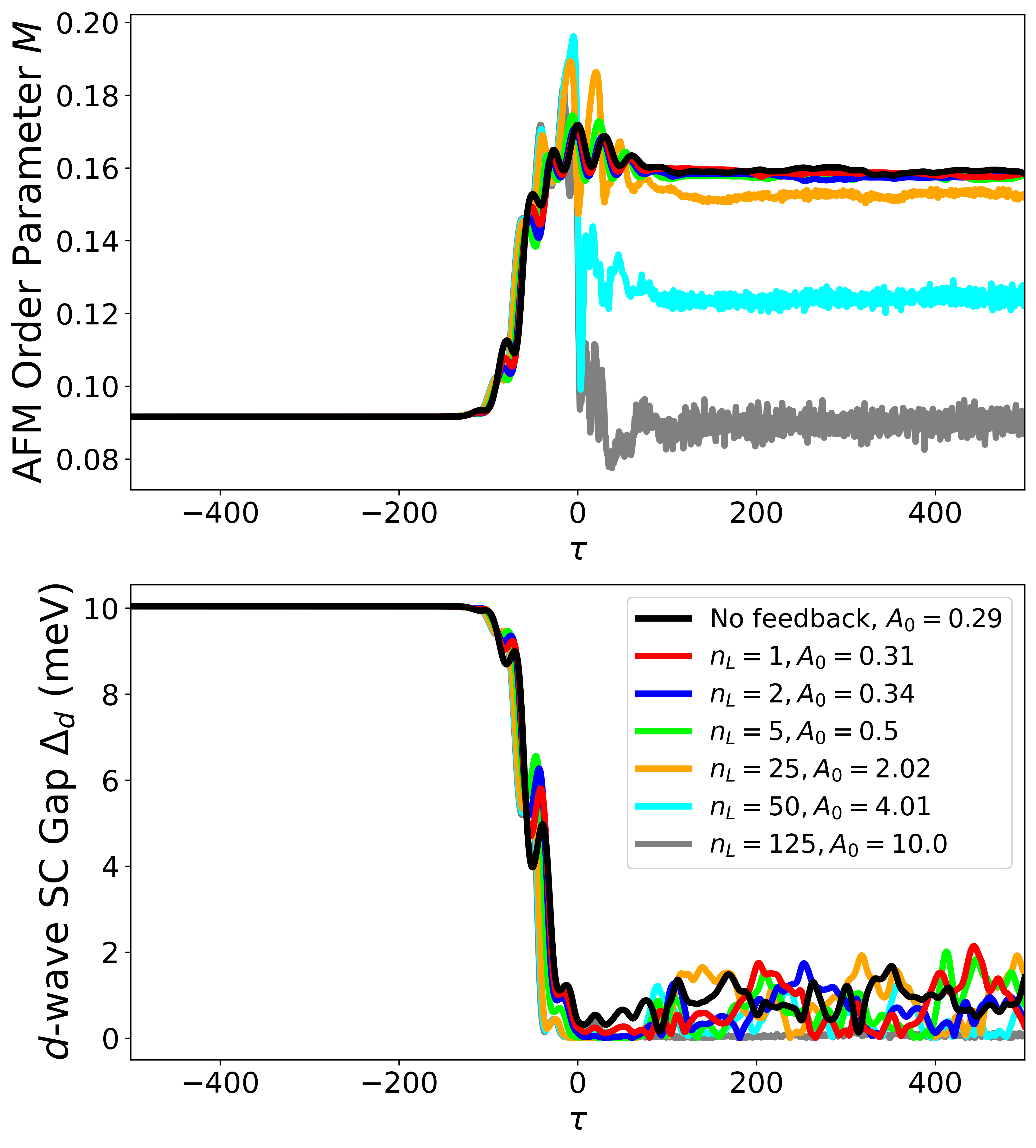}
    \caption{Order parameters during and after a laser pulse for several pulse amplitudes for a filling factor of $n=0.80$ in samples with a varying number of layers, with the pulse amplitudes chosen using Eq.~(\ref{eq:linear_response}) to attempt to match an amplitude of $A_0 = 10.0$ in a sample with 125 layers. For comparison, we have also included a plot where there is no feedback effect.}
    \label{fig:n080_nonlinear_response}
\end{figure}

This model breaks down, however, as the pulse amplitudes increase further.
In Fig.~\ref{fig:n080_nonlinear_response}, we find that at higher amplitudes (here the pulses were calibrated to match an amplitude of $A_0 = 10.0$ in a sample with $n_L=125$), while the linear response formula predicts that the current densities and order parameter responses should be similar across the different sample thicknesses, the actual dynamics vary substantially across the different system parameters.
The dynamics do still appear to be quite stable in the thin film limit (see for instance the $n_L\leq 5$ traces). However, for the thicker samples, which feature a stronger effective coupling between the current density and induced field, the order parameters appear to be more fragile than the linear response theory predicts.

This may highlight some limitations in our treatment of the thicker samples, especially at high field strengths.
Note that, throughout this work, we have modeled the system using only a single layer, and have included the effective feedback arising from a multi-layer system.
While this approximation appears to be accurate at low field strengths, it may break down in the strong field regime.
For instance, if we were to more accurately simulate a multi-layer system by including a separate simulation for each layer in the system, as well as incorporating the propagation time of the induced fields between layers, we would expect that the ``top layers'' (the ones receiving the laser stimulus first) would experience the largest fields, whereas the deeper layers would feel a smaller field, commensurate with the classical laser penetration depth.
Thus, we would expect to see qualitatively different behavior when comparing, for instance, the top and bottom layers of the sample, especially at high amplitude laser fields, which we have not accounted for in the present calculations.

\subsection{Current Density Spectroscopy}
In order to put our results on an experimental footing, we also calculated the power spectra of the induced electric field $\mbf{E}^\text{ind}$ due to the current density within the sample, which is given in the thin-film limit by
\begin{equation}
\mbf{E}^\text{ind}(t) = -\frac{\partial \mbf{A}^\text{ind}}{\partial t} = -\frac{\mu_0n_Lc_0c}{2}\mbf{J}(t)\;,
\end{equation}
and where the power spectrum is calculated (from the $x$-component of the induced electric field) by
\begin{equation}
    \label{eq:power_spectrum}
    S(\omega) = \left|\int_{-\infty}^\infty dt\, e^{i\omega t}E_x^{\text{ind}}(t)W(t)\right|^2.
\end{equation}
In Eq.~(\ref{eq:power_spectrum}), $W(t) = \exp(-t^2/2t_w^2)$ is a Gaussian window function centered at the center of the laser pulse, with a width $t_w =3\tau_d$. The window reduces contributions from the late-time portion of the signal, which reduces the effects of numerical noise and very low-frequency oscillations.
We find that increasing $t_w$ or omitting the window function entirely does not significantly alter the features in the current emission spectrum.
Without the window, however, the spectrum becomes noisier and exhibits additional small-scale oscillations which we associate to the finite simulation duration.

\begin{figure}
    \centering
    \includegraphics[width=0.95\linewidth]{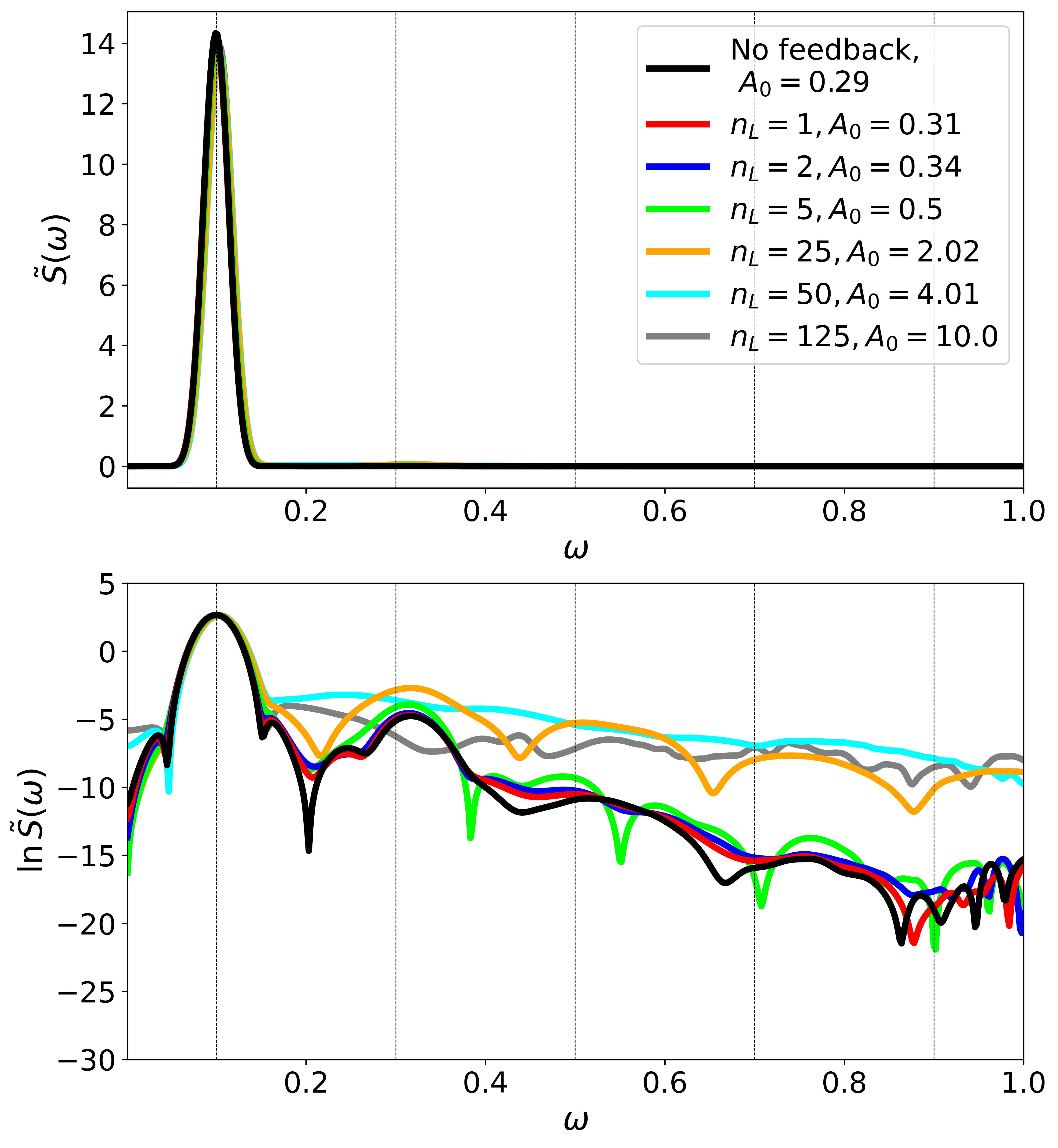}
    \caption{Linear (top) and log (bottom) scale plots of the normalized current emission spectral density $\tilde{S}(\omega)$ given by Eq.~(\ref{eq:ps_normalized}) for several pulse amplitudes selected using Eq.~(\ref{eq:linear_response}) to attempt to match an amplitude of $A_0 = 10.0$ in a sample with 125 layers. Odd harmonics are marked with vertical lines as a reference.}
    \label{fig:n080_nonlinear_power_spectrum}
\end{figure}

\begin{figure}
    \centering
    \includegraphics[width=0.95\linewidth]{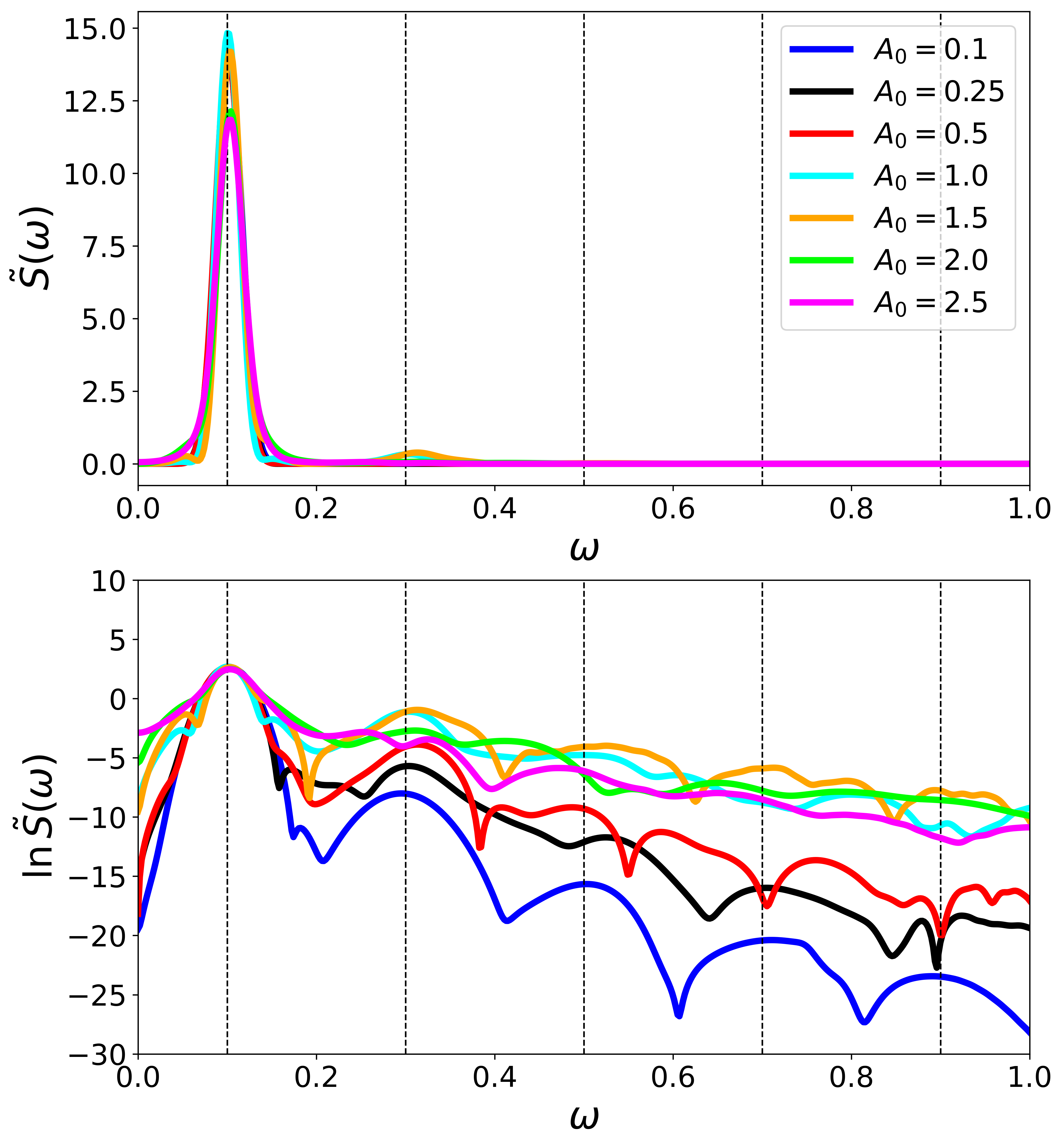}
    \caption{Linear (top) and log (bottom) scale plots of the normalized current emission spectral density $\tilde{S}(\omega)$ given by Eq.~(\ref{eq:ps_normalized}) for various pulse amplitudes in a $5$-layer thick sample. Odd harmonics are marked with vertical lines as a reference.}
    \label{fig:n080_power_spectrum}
\end{figure}

In order to more accurately consider the dependence of the power spectra on the pulse amplitude, and in particular, if there were any visible signatures in the pulse spectra when transitioning between the linear response regime at low pulse intensities and the response at higher intensities, we normalize $S(\omega)$ in Eq.~(\ref{eq:power_spectrum}) by the total photoemission energy $\int dt\,|E_x^\text{ind}|^2$, such that $\tilde{S}(\omega)$ represents the fraction of the total energy from the photoinduced current per unit $\omega$.
\begin{equation}
    \label{eq:ps_normalized}
    \tilde{S}(\omega) = \frac{\left|\int_{-\infty}^\infty dt\, e^{i\omega t}E_x^{\text{ind}}(t)\right|^2}{\int_{-\infty}^\infty dt\,|E_x^{\text{ind}}(t)|^2} \;.
\end{equation}
We have included plots of the resulting power spectra $\tilde{S}(\omega)$ for two sets of runs.
Figure~\ref{fig:n080_nonlinear_power_spectrum} shows $\tilde{S}(\omega)$ for pulses with varying amplitudes chosen according to Eq.~(\ref{eq:linear_response}) to match an amplitude of $A_0 = 10.0$ in a sample with 125 layers (the same runs as Fig.~\ref{fig:n080_nonlinear_response}).
We find that the higher pulse intensities are characterized by an increase in the spectral density around the odd higher harmonics, which are preferred due to the inversion symmetry of the system.
However, we also find that at very high pulse intensity, some of the spectral weight also shifts away from the harmonic peaks, creating a more broadband distribution of spectral mass, in addition to larger low frequency components that become more pronounced with higher pulse amplitudes.
We observe a clear separation between the spectral densities of the samples of $n_L \leq 5$ and $n_L\geq 25$ occurring simultaneously with the suppression of the AFM order parameter at these higher fields, which further indicates a breakdown of the validity of Eq.~(\ref{eq:linear_response}) in the strong-field limit.
Additionally, the pulses with varying amplitudes and a sample depth of 5 layers (same runs as Fig.~\ref{fig:n080_varying_amplitudes}) are shown in Fig.~\ref{fig:n080_power_spectrum}, which demonstrates similar redistribution of the power spectrum as the pulse amplitude is increased.

\section{Conclusion}
\label{sec:conclusion}
We have investigated the dynamics of an effective $t$-$t'$-$U$-$V$ Hubbard model for a $d$-wave superconductor in two (plus one out-of-plane) dimensions under the influence of a strong laser pump field across a large range of sample and pulse parameters.
In addition to the external laser field, the back-action from the photoinduced current density incorporated using the Maxwell equations, assuming a uniform response throughout the sample.
We have found that both the antiferromagnetic spin ordering and the $d$-wave superconducting ordering are affected by the laser pulse, and that the antiferromagnetic spin ordering can be enhanced at low and intermediate laser field strengths, with a simultaneous suppression in the superconducting order parameter.
We find that the deformation of the order parameters acts elastically at low laser field strengths, with both order parameters returning more or less to their equilibrium values, and that the profile and magnitude of the electronic response and order parameter oscillations are consistent with a classical doping-dependent AC conductivity at the peak pulse frequency.

At high pulse field amplitudes, we find that the order parameters are significantly deformed and do not return to equilibrium over the timescale of the simulation, indicative of a possible dynamical phase transition.
We find that the resulting state features suppressed superconducting and enhanced antiferromagnetic order, though we find that very high pulse intensities eventually suppress both order parameters due to the excitation and conduction across the system.
We also find signatures of this transition in the photoemission spectrum, which exhibits higher harmonic generation and a shift in the spectral weight toward a more broadband response, compared to the more sharply peaked spectrum in the linear response regime at low pulse intensities.

These results should be interpreted in light of limitations of the numerical approach, which conserves the $k$-dependent occupations, resulting in an extensive number of conserved quantities which may constrain the dynamics. In addition, our simulations assume that every layer experiences the same EM fields instead of explicitly modeling each layer separately. A useful direction for future work would be to model the full system including the back-action effects with a more general method, such as time-dependent variational Monte Carlo, which could provide a more rigorous assessment of the robustness of these findings.

\section{Acknowledgments}
We thank Dr. Wei Zhu for helpful discussion. 
This work was carried out under the auspices of the U.S. Department of Energy (DOE) National Nuclear Security Administration (NNSA) under Contract No. 89233218CNA000001. It was supported by the LANL LDRD Program and Quantum Science Center, a U.S. DOE Office of Science Quantum Information Science Research Center, and in part by Center for Integrated nanotechnologies, a DOE BES user facility, in partnership with the LANL Institutional Computing Program for computational resources.
B.F. was supported by the Klaus-Tschira
Stiftung under Grant No. 00.025.2025.

\bibliography{refs.bib}
\nocite{supplemental_materials}

\end{document}